\documentclass[10pt, twocolumn, notitlepage, superscriptaddress, ,nofootinbib,prl, longbibliography]{revtex4-2}
\usepackage{hyperref}
\hypersetup{hidelinks}

\usepackage{lipsum}
\usepackage{amsmath}
\usepackage{amssymb}
\usepackage{multirow}
\usepackage{verbatim}
\usepackage{bm}
\usepackage{graphicx}
\usepackage{dcolumn}
\usepackage{kotex}
\usepackage{subfigure}
\usepackage{makecell}

\usepackage{here}
\usepackage{braket}
\usepackage{lettrine}
\usepackage{times}
\usepackage{hhline}
\usepackage{tabularx}
\usepackage{calc}
\usepackage{soul}
\usepackage{orcidlink}
\usepackage{comment}

\begin{document}

\title{``Electronic Waterwheels": Generating Circularly Polarized Phonons by Single Linearly Polarized Light}

\author{Shengjie Zhang}

\affiliation{Beijing National Laboratory for Condensed Matter Physics and Institute of Physics, Chinese Academy of Sciences, Beijing 100190, China}

\author{Shiqi Hu}
\affiliation{Max-Born-Institut für Nichtlineare Optik und Kurzzeitspektroskopie, 12489 Berlin, Germany}

\author{Xianghe Feng}
\affiliation{Beijing National Laboratory for Condensed Matter Physics and Institute of Physics, Chinese Academy of Sciences, Beijing 100190, China}
\affiliation{School of Physical Sciences, University of Chinese Academy of Sciences, Beijing 100190, China}

\author{Qing Yang}
\affiliation{College of Physics and Electronic Science, Hubei Key Laboratory of Photoelectric Materials and Devices, Hubei Normal University, Huangshi, 435002, China}

\author{Daqiang Chen}
\affiliation{Beijing National Laboratory for Condensed Matter Physics and Institute of Physics, Chinese Academy of Sciences, Beijing 100190, China}

\author{Sheng Meng}
\email{smeng@iphy.ac.cn}
\affiliation{Beijing National Laboratory for Condensed Matter Physics and Institute of Physics, Chinese Academy of Sciences, Beijing 100190, China}
\affiliation{School of Physical Sciences, University of Chinese Academy of Sciences, Beijing 100190, China}
\affiliation{Songshan Lake Materials Laboratory, Dongguan, Guangdong 523808, China}

\begin{abstract}
Circularly polarized phonons carrying finite angular momentum have attracted considerable attention owing to their close connections to magnetism, angular momentum transport, and topological materials driven by phonons. Their generation is generally thought to require circularly polarized terahertz fields or dynamics mediated by spins. Here, we demonstrate that a single linearly polarized laser pulse can generate such phonons in nonmagnetic materials. When the laser polarization is rotated away from a mirror direction of the lattice, the atomic motion associated with two degenerate phonon modes evolves from linearly to circularly polarized motion, giving rise to finite phonon angular momentum. Their handedness can be deterministically switched by reflecting the laser polarization across a mirror axis. This circular polarization originates from symmetry breaking caused by light in the nonequilibrium electronic subsystem, which sets a finite relative phase between the coupled degenerate phonon modes. These findings establish a route to generating circularly polarized
phonons with controllable handedness in nonmagnetic materials
using linearly polarized light.
\end{abstract}

\maketitle

Circularly polarized phonons \cite{Zhang2014,Juraschek2025} are lattice excitations in which rotational ionic motion can give rise to finite angular momentum. Their interactions with electrons \cite{Juraschek2017,Basini2024,Ren2021}, spins \cite{Ren2024,Che2025,Wu2025,Bonini2023,Yang2025} and heat currents \cite{Li2020,Grissonnanche2019} open up a range of pathways to manipulate material properties \cite{Shin2018,Zhang2023,Davies2024}. With the advent of ultrafast techniques, these phonons have been placed at the center of an increasing number of nonequilibrium phenomena. For example, in the ultrafast Einstein--de Haas effect \cite{Dornes2019}, they can act as an angular momentum reservoir for demagnetization \cite{Tauchert2022,Choi2024}, while their large effective magnetic moment \cite{Juraschek2022,Chaudhary2023,Luo2023,Nova2017} enables a pronounced impact on magnetic order. Moreover, as an effective handle on orbital electronic motion, circularly polarized phonons have been proposed as a route toward generating orbital currents and Floquet topological states \cite{Yao2022,Zhang2024,Juraschek2019,Nabei2026,Hubener2018}. These features establish such phonons as a promising platform for dynamical control of material properties, fueling rapidly growing interest in this field.

In practice, phonons carrying angular momentum have been observed in a wide variety of materials. They arise naturally in systems with broken inversion symmetry, such as monolayer transition metal dichalcogenides \cite{Zhu2018}, and in structurally chiral crystals including quartz \cite{Ueda2023,Ohe2024} and $\alpha$-HgS \cite{Ishito2023}. In materials hosting magnetic atoms, spin dynamics can also transfer angular momentum to the lattice and thereby induce circularly polarized phonons \cite{Tauchert2022,Ma2024}. By contrast, in crystals with inversion symmetry lacking structural chirality and magnetic constituents, circularly polarized phonons are typically generated with an external magnetic field \cite{Baydin2022} or circularly polarized driving fields \cite{Kahana2024,Minakova2025}. These established routes leave open whether a single linearly polarized laser pulse can generate circularly polarized phonons with finite angular momentum in nonmagnetic, nonchiral materials.

\begin{figure}[!t]
    \centering
    \includegraphics[width=1.00\columnwidth]{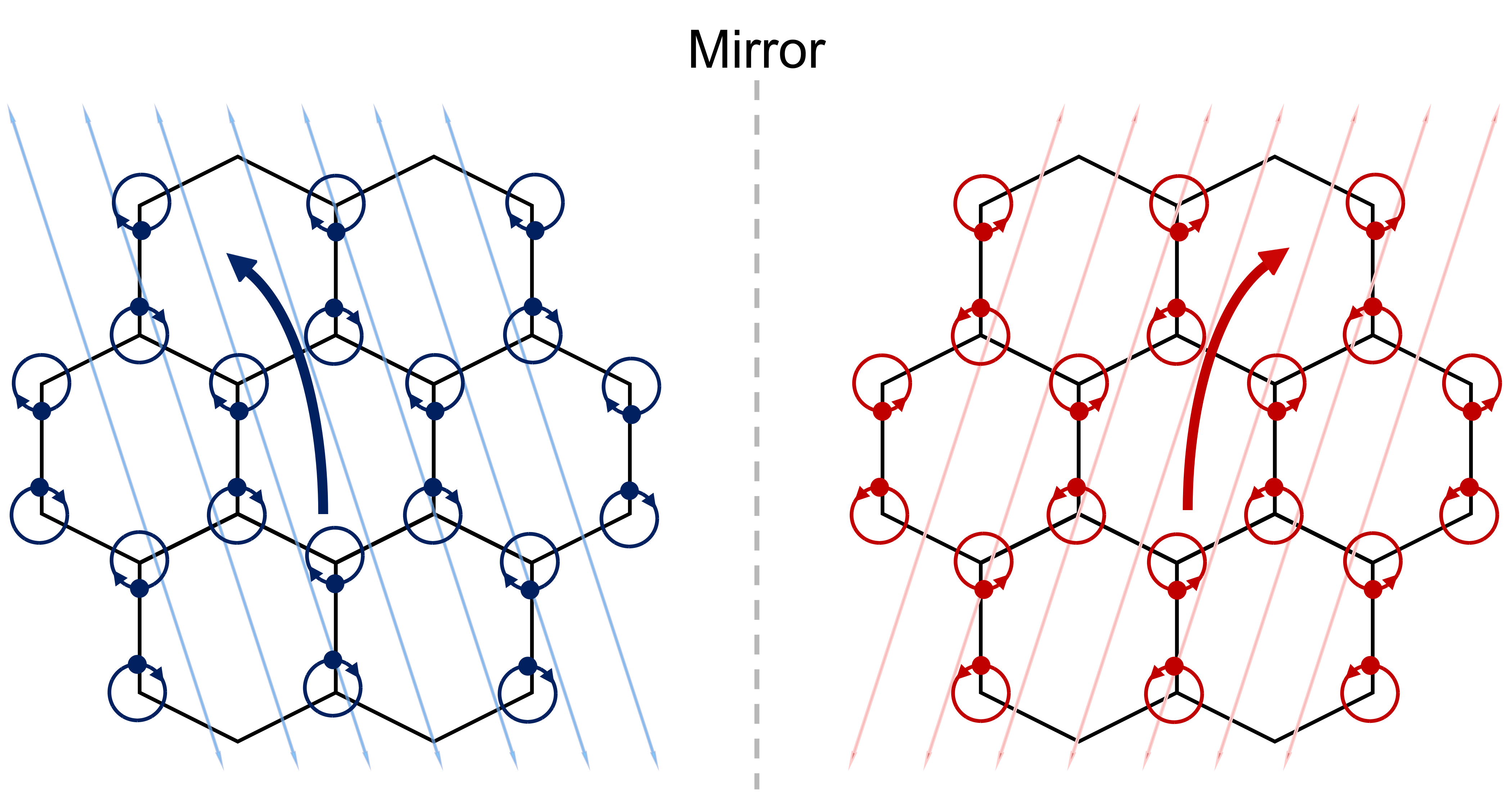}
    \caption{\textbf{Schematic of generation of phonons carrying angular momentum by a single linearly polarized laser pulse.} Linearly polarized light (arrow with two heads) breaks the mirror symmetry of graphene and induces a rotating electronic response (arrow with one head); the resulting force drives circularly polarized phonons via coupling between electrons and phonons.
}
    \label{FIG1}
\end{figure}

Here, we theoretically predict that a single linearly polarized
light pulse can generate and control circularly polarized phonons
(Fig.~\ref{FIG1}). We simulate the laser-driven dynamics using time-dependent density functional theory (TDDFT)~\cite{Runge1984,Meng2008,Lian2018} combined with Ehrenfest molecular dynamics~\cite{Tully1990}.
 Using graphene as a prototypical example, we find that a linearly polarized laser can produce such phonons when its polarization is oriented away from a mirror axis, thereby breaking the relevant mirror symmetry, whereas polarization along a mirror direction excites only linearly polarized phonons. Reflecting the pump polarization direction across a mirror axis further reverses the sense of rotation of the induced atomic motion, and the phonon amplitude is tunable by the laser fluence. This prediction could be tested experimentally using time-resolved
circular Raman spectroscopy. Light breaks symmetry in the photoexcited electronic subsystem. Through electron–phonon coupling, this generates the relative phase between degenerate phonon modes required for circular polarization. Beyond graphene, the same mechanism applies to other materials, including monolayer hexagonal boron nitride (hBN) and bulk GaN. These results establish linearly polarized light as a powerful route to ultrafast control of phonon angular momentum.

\begin{figure*}[t]
    \centering
    \includegraphics[width=18cm]{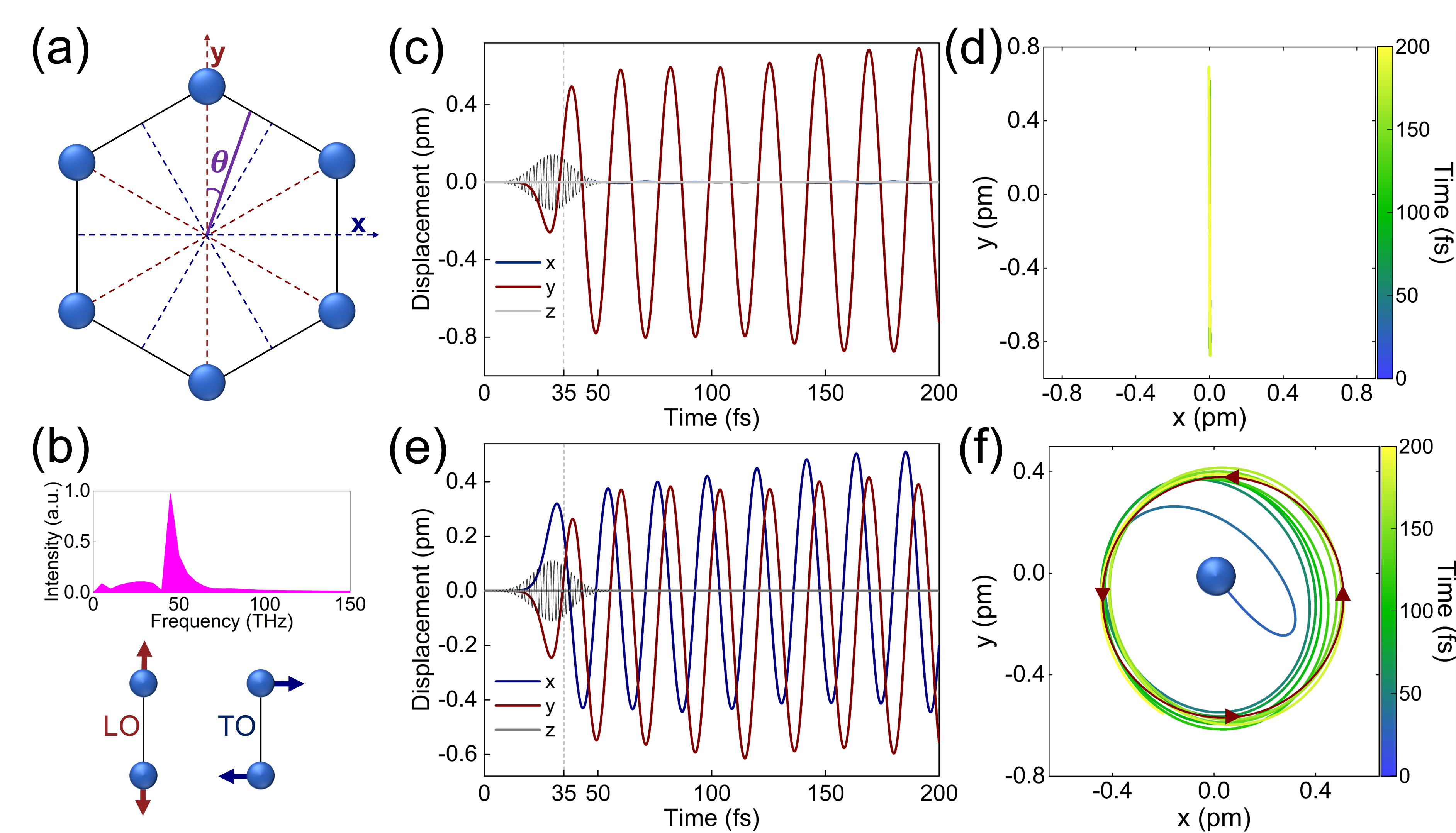}
    \caption{\textbf{ Circularly polarized phonons driven by a single linearly polarized laser pulse.} (a) Crystal structure of graphene. The red and blue dashed lines denote the two mirror directions, armchair and zigzag, respectively. The purple line indicates the polarization direction of the normally incident linearly polarized light. The C atom at the lower left is the one whose displacement and trajectory are shown. (b) Top: Fourier spectra of the lattice trajectories. Bottom: the two phonon modes that dominate the lattice dynamics. (c,e) Atomic displacements of a representative C atom along the $x$, $y$, and $z$ directions for $\theta=0^\circ$ and $18^\circ$, respectively; the thin black line indicates the optical field with a fluence of 1.61 mJ/cm$^2$ and a photon energy of 2.76 eV. (d,f) Trajectory in the $xy$ plane of the same C atom for $\theta=0^\circ$ and $18^\circ$, respectively. The red circle in (f) shows a circle fitted by the least squares method to the atomic trajectory after 120 fs.
}
    \label{FIG2}
\end{figure*}

Fig.~\ref{FIG2}(a) shows the honeycomb lattice of monolayer graphene~\cite{CastroNeto2009}, with the zigzag and armchair directions marked by blue and red dashed lines. The purple line denotes the pump polarization at angle $\theta$. When the pump is aligned with a mirror direction, the corresponding mirror symmetry is preserved and requires the out-of-plane phonon angular momentum
$J_z^{\mathrm{ph}}$ to vanish. Away from a mirror direction, the field is not invariant under reflection, lifting this symmetry constraint and allowing finite $J_z^{\mathrm{ph}}$. The linearly polarized pulse has a Gaussian envelope and a typical fluence of 1.61 mJ/cm$^2$ (Supplemental Sec. S1~\cite{Zhang2026}).

At $\theta=0^\circ$, the carbon (C) atom starts moving about 20 fs after excitation and exhibits a peak-to-peak displacement of approximately 0.8 pm along the $(y)$ direction near 35 fs [Fig.~\ref{FIG2}(c)]. The $x$ and $z$
displacements remain negligible because the $xy$ and vertical armchair
mirror planes are preserved, forbidding optical motion along these
directions. The Fourier spectrum [Fig.~\ref{FIG2}(b), top] peaks near
45 THz, identifying the doubly degenerate $E_{2g}$ modes at $\Gamma$, which have the highest phonon frequency and give rise to the graphene Raman G peak
\cite{Ferrari2013}; their eigenvectors are shown below. The straight trajectory along $y$ in Fig.~\ref{FIG2}(d) confirms linear phonon
polarization.

Mirror symmetry is broken by rotating the laser polarization away from a mirror axis (Fig.~\ref{FIG2}(a)). Here, a clockwise rotation of the polarization direction corresponds to $\theta > 0^\circ$. In Fig.~\ref{FIG2}(e), we demonstrate the response of the C atom at $\theta = 18^\circ$. Since the
$xy$ plane remains a mirror plane, motion along the $z$ direction remains forbidden. However, the C atom exhibits significant motion in both the $x$ and $y$ directions. More strikingly, the $x$ and $y$ motions exhibit a finite phase difference that is neither zero nor $\pi$, which indicates that the motion of the C atom is no longer linearly polarized. The trajectory in Fig.~\ref{FIG2}(f) clearly demonstrates this point. In the initial 35 fs, the atomic trajectory is relatively close to linear; thereafter, the trajectory gradually transitions into a counterclockwise curved path, and a stable circular trajectory of atomic motion emerges after 60 fs. The two carbon atoms in one unit cell exhibit nearly equal and opposite instantaneous
displacements throughout the dynamics (Supplemental Fig. S4~\cite{Zhang2026}),
confirming the optical character of the motion. This circular trajectory arises from the coherent superposition of two E$_{2g}$ modes as shown in Fig.~\ref{FIG2}(b). Here, the red line represents the fitted circle \cite{6312298} obtained by fitting the stable trajectory after 120 fs, with a radius of 0.47 pm. The total internal
energy remains conserved after the pulse (Supplemental Fig. S2~\cite{Zhang2026}). These results provide direct evidence that linearly polarized light can generate phonons carrying angular momentum.

The phonon angular momentum per unit cell is given by~\cite{Zhang2014}
\begin{equation}
J^{\mathrm{ph}}_z=\sum_{I=1,2}M_I\left(\mathbf{u}_I\times\dot{\mathbf{u}}_I\right)_z,
\end{equation}
where $\mathbf{u}_I$ denotes the displacement of the $I$th carbon atom ($I=1,2$) in a unit cell, and $M_I$ is the mass of $I$ th atom. For the fitted circular trajectory, we obtain $J_z^{\mathrm{ph}}=0.024\hbar$ per unit cell. For comparison, the motion of a C atom in the $xy$ plane at $\theta = 30^\circ$ is presented in Fig.~S8 of the Supplemental Material~\cite{Zhang2026}; unlike the previous case, the vibrations in the $x$ and $y$ directions are in phase, which results in a linear trajectory.

\begin{figure}[t]
    \centering
    \includegraphics[width=0.98\columnwidth]{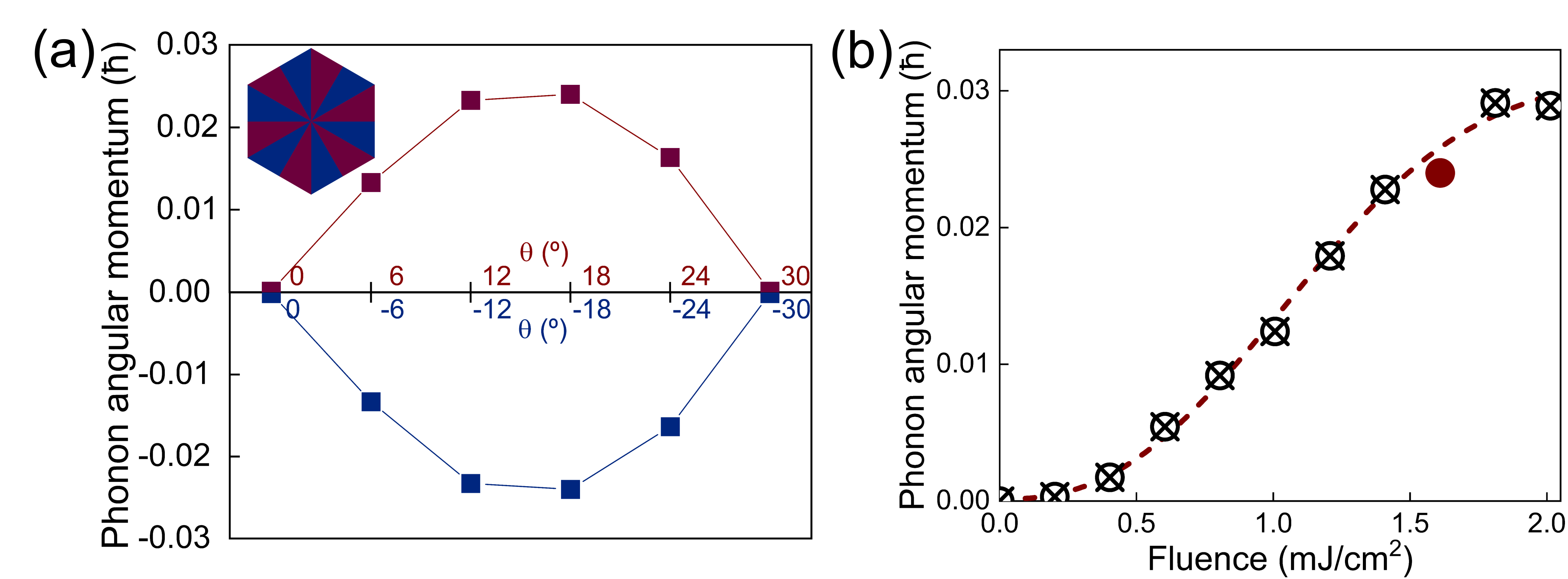}
    \caption{\textbf{Tuning the phonon angular momentum.}
(a) Angular momentum of the phonons in one unit cell as a function of the polarization angle. Inset: sign of $J^{\mathrm{ph}}_z$ over $\theta=0^\circ$--$360^\circ$, with red (blue) indicating positive (negative) values. (b) Phonon angular momentum induced at $\theta=18^\circ$ as a function of laser fluence. The red circle corresponds to the atomic trajectory shown in Fig.~\ref{FIG2}(f).}

    \label{FIG3}
\end{figure}

Because the generation of phonon angular momentum arises from breaking of mirror symmetry by light, the laser polarization provides a direct control knob. Figure~\ref{FIG3}(a) shows the dependence of $J^{\mathrm{ph}}_z$ on the polarization angle $\theta$. $J^{\mathrm{ph}}_z$ vanishes at $\theta = 0^\circ$ and $30^\circ$, where the polarization is aligned with mirror directions. Away from these directions, $J^{\mathrm{ph}}_z$ increases and reaches a maximum of $0.024~\hbar$ at $\theta = 18^\circ$, before decreasing back to zero as the polarization approaches the next mirror direction.
The corresponding ionic trajectories evolve from linear to elliptical
or nearly circular and back to linear as $\theta$ varies from
$0^\circ$ to $30^\circ$, with rotating motion at all sampled
intermediate angles (Supplemental Fig. S5~\cite{Zhang2026}).

Because phonon angular momentum is an axial vector, mirror reflection
maps $\theta$ to $-\theta$ and $J_z^{\mathrm{ph}}$ to
$-J_z^{\mathrm{ph}}$. The lower panel of Fig.~\ref{FIG3}(a)
confirms this relation. Graphene's rotational symmetry extends it from
$-30^\circ\leq\theta\leq30^\circ$ to all angles. In the inset, red
and blue indicate positive and negative $J_z^{\mathrm{ph}}$,
respectively, and the boundaries mark linear phonon motion. The
magnitude increases with fluence and saturates near $0.030~\hbar$
per unit cell at $2.01~\mathrm{mJ/cm^2}$ [Fig.~\ref{FIG3}(b)].
The corresponding atomic trajectories change in amplitude and
ellipticity across the fluence scan (Supplemental
Fig. S6~\cite{Zhang2026}).

The gradual buildup of the relative phase between the atomic
displacement components in Fig.~\ref{FIG2}(e) suggests that pulse
duration may also affect the motion. Indeed, at $\theta=18^\circ$
and a photon energy of $2.76$~eV, varying the pulse full width at
half maximum (FWHM) changes the trajectory from nearly circular to
elliptical (Supplemental Fig. S7~\cite{Zhang2026}). Across the
fluence and FWHM scans, the rotation sense is unchanged and
$J_z^{\mathrm{ph}}$ remains finite. The polarization angle, fluence, and FWHM scans show robust generation of finite phonon angular momentum under the sampled conditions away from mirror directions. The same pump parameters also control atomic trajectories and thus provide a means to tune lattice dynamics.

A single linearly polarized pulse generates and controls phonon angular momentum in graphene despite carrying no angular momentum itself. What causes the force on the nuclei to rotate?

 The graphene $E_{2g}$ modes are infrared
inactive, and the pump frequency lies far above the phonon frequencies,
excluding direct resonant driving. The nonequilibrium electronic subsystem driven by the pump couples to the
lattice through the force exerted by electrons on ions. The ionic motion therefore need
not follow the pump polarization: it is driven by the evolving
electronic force which provides the channel for
angular momentum transfer. The electronic contribution to the Ehrenfest force is
\begin{equation}
\mathbf{F}_I = -\sum_i \nabla_I\left\langle \Psi_i (t)\left|  \hat H(t) \right| \Psi_i(t) \right\rangle,
\label{eq:force}
\end{equation}
where $\Psi_i(t)$ is a Kohn--Sham orbital evolving in time and $\hat H(t)$ is the electronic
Hamiltonian.

To compare this microscopic force with established descriptions of
coherent phonon generation~\cite{Shinohara2010}, including impulsive stimulated Raman
scattering (ISRS) and displacive excitation of coherent phonons (DECP),
we project it onto the phonon modes:
$\mathcal{F}_\nu(t)=\sum_{I\alpha}
e_{I\alpha}^{(\nu)}F_{I\alpha}(t)/\sqrt{M_I}$,
where $e_{I\alpha}^{(\nu)}$ is the normalized phonon eigenvector
component and $\mathcal F_\nu$ is the generalized force conjugate
to the mass weighted normal coordinate $Q_\nu$.

In the weak field regime far from resonance, the photoinduced mode force
reduces to the Raman force
$\mathcal{F}_\nu^{\mathrm{Ram}}(t)
=(1/2)\sum_{\alpha\beta}
\mathcal{R}_{\alpha\beta}^{(\nu)}
 E_\alpha(t)E_\beta(t)$,
where $\mathcal{R}_{\alpha\beta}^{(\nu)}
=\partial\chi_{\alpha\beta}/\partial Q_\nu$ is the equilibrium Raman
tensor. A sufficiently
short Raman force gives the ISRS limit, whereas a rapidly established,
persistent force induced by excited populations gives the DECP limit.
The Ehrenfest framework evaluates the evolving electronic force without presupposing either limit.

The observed phonon angular momentum requires a relative phase
between the two $E_{2g}$ components. We first test whether the
equilibrium Raman tensor without photoexcited
electrons can independently account for it. The Raman tensors for graphene's two $E_{2g}$ modes within the
plane are~\cite{Budde2016}
\begin{equation}
\mathcal{R}^{(1)}
=r\begin{pmatrix}
1 & 0 \\
0 & -1
\end{pmatrix},
\qquad
\mathcal{R}^{(2)}
=r\begin{pmatrix}
0 & 1 \\
1 & 0
\end{pmatrix},
\end{equation}
with a common coefficient $r$. For a fixed linear polarization
$\mathbf{E}(t)=E(t)(\sin\theta,\cos\theta)$,
the Raman forces take the form
$\mathcal{F}_1^{\mathrm{Ram}}(t)=c_1E^2(t)$ and
$\mathcal{F}_2^{\mathrm{Ram}}(t)=c_2E^2(t)$,
where $c_1$ and $c_2$ are time-independent coefficients
determined by the Raman tensors and the polarization direction.
The two forces therefore share the same temporal dependence.
Thus, the equilibrium Raman tensor structure alone cannot
generate the observed phonon angular momentum.

To examine nuclear motion following direct optical excitation of
phonons without electronic excitation, we initialize linearly
polarized optical phonons in graphene and hBN through nuclear
displacements and propagate them without a laser field. The motion
remains linear even away from mirror axes (Supplemental
Fig. S9~\cite{Zhang2026}). Thus, directly exciting linearly polarized
phonons without electronic excitation does not produce the observed
rotation.

These controls support an electronic origin of the rotating force.
A multipole expansion of the Ehrenfest force in ~Eq.~\eqref{eq:force}
relates it to the local photoinduced dipole (Supplemental
Sec.~S2~\cite{Zhang2026}):

\begin{equation}
\delta\mathbf{F}_I(t)
\simeq
\mathbf{C}_I\mathbf{d}_I(t).
\label{eq:force_linear}
\end{equation}
Here, $\mathbf d_I(t)$ is the local photoinduced dipole around
nucleus $I$, and $\mathbf C_I$ maps it onto the ionic force.
This relation transfers the temporal structure of the electronic
response: a fixed dipole direction produces a fixed force direction,
while rotation requires different temporal responses of the
in-plane components.

\begin{figure}[t]
    \centering
    \includegraphics[width=1.00\columnwidth]{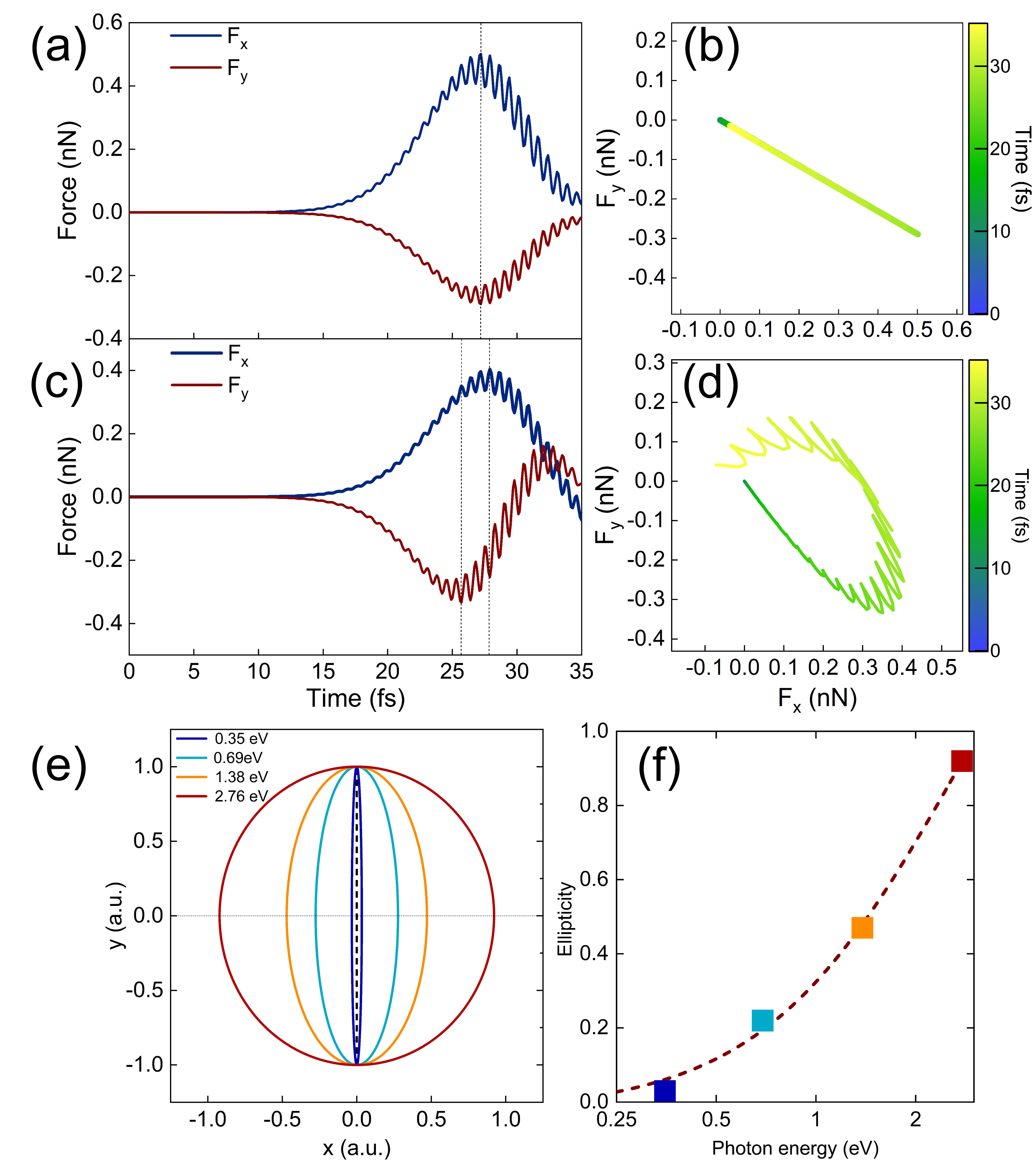}
    \caption{\textbf{Photoinduced forces and photon-energy
dependence of the ionic trajectories.}
(a,b) Force components $F_x$ and $F_y$ on a C atom and
the corresponding trajectory in the $F_x$--$F_y$ plane for
$\theta=30^\circ$. (c,d) Same as (a,b), but for $\theta=18^\circ$.
In (a--d), all atoms are held fixed at their equilibrium positions.
(e) Fitted atomic trajectories for different pump photon energies.
The trajectory amplitudes are normalized, and the major axes are
aligned along $y$. The original atomic trajectories are shown in
Fig.~S11 of the Supplemental Material~\cite{Zhang2026}.
(f) Ellipticity of the fitted trajectories in (e) as a function
of pump photon energy, with a logarithmic horizontal axis.}

    \label{FIG4}
\end{figure}

Fig.~\ref{FIG4} compares the photoinduced forces on a C atom for
different pump polarizations, with all atoms fixed at their equilibrium
positions to exclude lattice backaction. We examine the first 35 fs,
covering phonon generation up to the first displacement maximum in
Fig.~\ref{FIG2}. For excitation along the zigzag direction ($\theta=30^\circ$), both force components
appear after 10 fs without an appreciable relative temporal phase
[Fig.~\ref{FIG4}(a)]. Their straight trajectory [Fig.~\ref{FIG4}(b)]
reflects the preserved mirror symmetry, consistent with the linear
phonon motion in Supplemental Fig.~S8~\cite{Zhang2026}.

At $\theta = 18^\circ$ (corresponding to the laser configuration in Fig.~\ref{FIG2}(e)), the force on the atom still has both $x$ and $y$ components. In contrast to the case at $\theta = 30^\circ$, a clear phase difference emerges between the two components. Fig.~\ref{FIG4}(d) shows the force trajectory in the $F_x$--$F_y$ plane, revealing a driving force whose direction rotates counterclockwise. The relative time delay between the force components is converged with
respect to the numerical parameters (Supplemental
Material~\cite{Zhang2026}). This rotating force is consistent with the circular phonon
trajectory in Fig.~\ref{FIG2}(f) and supports its electronic origin.

The different temporal responses arise from the electronic
anisotropy of graphene under the linearly polarized pump. The optical field can be decomposed into $x$ and $y$ components. For linearly polarized light, these two components have the same frequency and phase. In a material with an isotropic response along the two directions, the induced dipoles would also have the same frequency and phase. Eq.~\eqref{eq:force_linear} then implies that the corresponding Ehrenfest forces would be in phase and oscillate at the same frequency, giving rise to linearly polarized phonons.

Nevertheless, the armchair and zigzag directions in graphene are only approximately equivalent in the Dirac cones near the Fermi level (see Fig.~S10 of the Supplemental Material~\cite{Zhang2026}). Away from the Fermi level, graphene no longer exhibits an isotropic electronic response~\cite{Nakada1996,Krauss2010}. The resulting anisotropy can be characterized by the electron group velocity along different directions, $v_n^\alpha(\mathbf{k})=\hbar^{-1}\partial E_n(\mathbf{k})/\partial k_\alpha$. For example, at $1.38~\mathrm{eV}$ above the Fermi level, $|v_{K-\Gamma}|/|v_{K-M}|\simeq 2.75$. This anisotropic electronic response generates a relative phase shift between the responses along the two directions, which is inherited by the Ehrenfest forces and ultimately drives rotating phonon motion, in a way similar to a classical waterwheel. We therefore refer to this microscopic mechanism as the “electronic waterwheel” effect.

We further establish the role of electronic anisotropy in generating phonon angular momentum by varying the excitation photon energy. Figs.~\ref{FIG4}(e) and \ref{FIG4}(f) show the fitted lattice trajectories and corresponding ellipticity, with the trajectories provided in Supplemental Fig. S11~\cite{Zhang2026}. As the pump photon energy decreases, the excitation probes the more isotropic electronic dispersion near the Dirac point, and the lattice motion evolves from nearly circular to linear.

\begin{figure}[t]
    \centering
    \includegraphics[width=1.00\columnwidth]{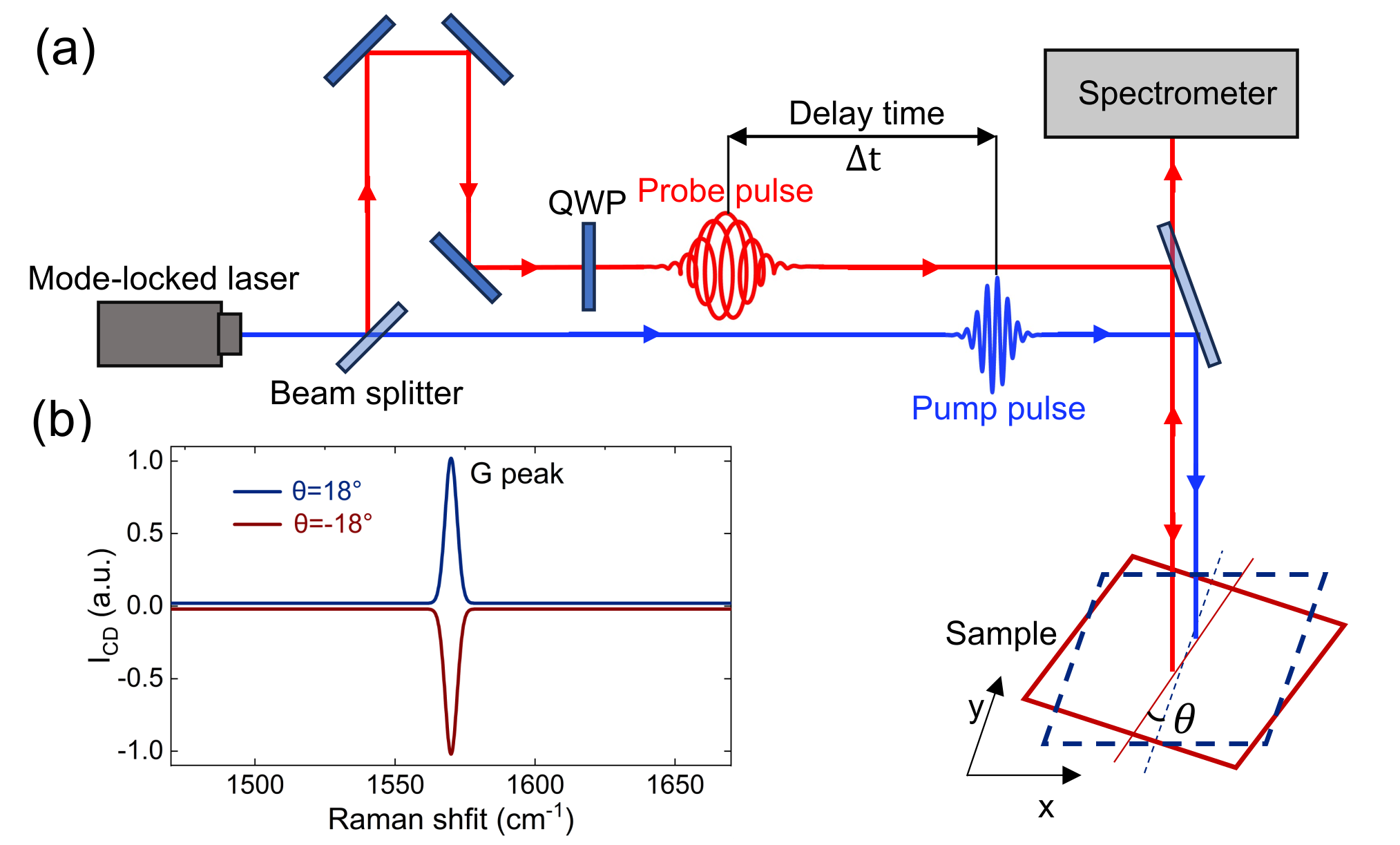}
   \caption{\textbf{Proposed detection of phonon angular momentum induced by the pump.}
(a) Time-resolved circular Raman scheme using a linearly polarized
pump and a delayed circularly polarized probe generated by a quarter-wave plate (QWP). (b) Expected circular dichroism signal near
the graphene G peak for $\theta=\pm18^\circ$. The setup and signal shown here illustrate a proposed future
experiment; no measurements were performed in this work. The probe and detection
process are not included in the simulations.}
    \label{FIG5}
\end{figure}

We propose time-resolved circular Raman spectroscopy as a possible
experimental test of our prediction [Fig.~\ref{FIG5}(a)]. A linearly
polarized pump generates phonons carrying angular momentum, and
a delayed circularly polarized probe measures their helicity-dependent
Raman response. The difference between the two opposite circular
polarization configurations defines the circular dichroism signal,
$I_{\mathrm{CD}}\equiv I_{R/L}-I_{L/R}$. Rotating the sample varies
the angle $\theta$ between the pump polarization and the crystal
axes. Reversing $\theta$ reverses the phonon rotation and hence
the sign of $I_{\mathrm{CD}}$, as illustrated in
Fig.~\ref{FIG5}(b). This detection scheme is proposed for future
experiments; our simulations include only the dynamics driven
by the linearly polarized pump, with no probe field.

Beyond graphene, this mechanism may provide a route to generating
phonon angular momentum in other materials. As shown in Fig.~S12
of the Supplemental Material~\cite{Zhang2026}, linearly polarized
light also excites phonons carrying angular momentum in systems
of lower symmetry, including monolayer hBN and bulk GaN, when
its polarization is rotated away from mirror axes. Adjusting the
pump parameters may further allow control over the shapes of
the ionic trajectories.

In conclusion, we have shown that a single linearly polarized laser pulse can generate and control phonon angular momentum in materials. This finding is unexpected because the driving field carries no angular momentum and the systems considered here are nonmagnetic and structurally nonchiral. When the pump polarization is rotated away from a mirror axis, photoexcited electrons develop a rotating response and exert a force whose direction rotates in time. This force drives atomic motion and generates phonon angular momentum. The sense of rotation is controlled by the pump polarization, while the magnitude of the phonon angular momentum can be tuned by the polarization, fluence, and pulse duration. Recent observations of gap opening induced by linearly polarized light in graphene~\cite{Wang2026} further suggest a route to realizing topological gaps at graphene Dirac points through the phonon mechanism identified here. Our work thus establishes a powerful route to ultrafast control of phonon angular momentum, opening opportunities to control material chirality, magnetism, and topology with phonons driven by linearly polarized light.

\acknowledgements
We acknowledge helpful discussions with Dr. Faran Zhou and partial financial support from the National Key Research and Development Program of China (No. 2021YFA1400201, No.~2024YFA1408603), National Natural Science Foundation of China (No. 12450401, No. 12304096, No. 12025407, No. 12404267), and Chinese Academy of Sciences (No. YSBR-047 and No. YSBR-120).

\bibliography{BibRef}

@article{Zhang2014,
author = {Zhang, Lifa and Niu, Qian},
doi = {10.1103/PhysRevLett.112.085503},
issn = {00319007},
journal = {Phys. Rev. Lett.},
number = {8},
pages = {085503},
title = {{Angular momentum of phonons and the Einstein-de Haas effect}},
volume = {112},
year = {2014}
}

@article{Yao2022,
author = {Yao, Dapeng and Murakami, Shuichi},
doi = {10.1103/PhysRevB.105.184412},
issn = {24699969},
journal = {Phys. Rev. B},
number = {18},
pages = {184412},
publisher = {American Physical Society},
title = {{Chiral-phonon-induced current in helical crystals}},
volume = {105},
year = {2022}
}

@article{Basini2024,
author = {Basini, M. and Pancaldi, M. and Wehinger, B. and Udina, M. and Unikandanunni, V. and Tadano, T. and Hoffmann, M. C. and Balatsky, A. V. and Bonetti, S.},
doi = {10.1038/s41586-024-07175-9},
issn = {14764687},
journal = {Nature},
number = {8008},
pages = {534--539},
publisher = {Springer US},
title = {{Terahertz electric-field-driven dynamical multiferroicity in SrTiO$_3$}},
volume = {628},
year = {2024}
}

@article{Che2025,
author = {Che, Mengqian and Liang, Jinxuan and Cui, Yunpeng and Li, Hao and Lu, Bingru and Sang, Wenbo and Li, Xiang and Dong, Xuebin and Zhao, Le and Zhang, Shuai and Sun, Tao and Jiang, Wanjun and Liu, Enke and Jin, Feng and Zhang, Tiantian and Yang, Luyi},
doi = {10.1103/PhysRevLett.134.196906},
issn = {10797114},
journal = {Phys. Rev. Lett.},
number = {19},
pages = {196906},
pmid = {40446259},
publisher = {American Physical Society},
title = {{Magnetic Order Induced Chiral Phonons in a Ferromagnetic Weyl Semimetal}},
url = {https://doi.org/10.1103/PhysRevLett.134.196906},
volume = {134},
year = {2025}
}

@article{Ren2024,
author = {Ren, Shang and Bonini, John and Stengel, Massimiliano and Dreyer, Cyrus E. and Vanderbilt, David},
doi = {10.1103/PhysRevX.14.011041},
issn = {21603308},
journal = {Phys. Rev. X},
number = {1},
pages={011041},
title = {{Adiabatic Dynamics of Coupled Spins and Phonons in Magnetic Insulators}},
volume = {14},
year = {2024}
}

@article{Shin2018,
author = {Shin, Dongbin and H{\"{u}}bener, Hannes and {De Giovannini}, Umberto and Jin, Hosub and Rubio, Angel and Park, Noejung},
doi = {10.1038/s41467-018-02918-5},
issn = {20411723},
journal = {Nat. Commun.},
number = {1},
pages = {638},
pmid = {29434265},
publisher = {Springer US},
title = {{Phonon-driven spin-Floquet magneto-valleytronics in MoS$_2$}},
url = {http://dx.doi.org/10.1038/s41467-018-02918-5},
volume = {9},
year = {2018}
}

@article{Zhang2023,
author = {Zhang, Shengjie and Pei, Yufei and Hu, Shiqi and Wu, Na and Chen, Da-Qiang and Lian, Chao and Meng, Sheng},
doi = {10.1088/0256-307X/40/7/077502},
issn = {17413540},
journal = {Chin. Phys. Lett.},
number = {7},
pages = {077502},
title = {{Light-induced phonon-mediated magnetization in monolayer MoS$_{2}$}},
volume = {40},
year = {2023}
}

@article{Juraschek2025,
author = {Juraschek, Dominik M. and Geilhufe, R. Matthias and Zhu, Hanyu and Basini, Martina and Baum, Peter and Baydin, Andrey and Chaudhary, Swati and Fechner, Michael and Flebus, Benedetta and Grissonnanche, Gael and Kirilyuk, Andrei I. and Lemeshko, Mikhail and Maehrlein, Sebastian F. and Mignolet, Maxime and Murakami, Shuichi and Niu, Qian and Nowak, Ulrich and Romao, Carl P. and Rostami, Habib and Satoh, Takuya and Spaldin, Nicola A. and Ueda, Hiroki and Zhang, Lifa},
doi = {10.1038/s41567-025-03001-9},
issn = {17452481},
journal = {Nat. Phys.},
number = {10},
pages = {1532--1540},
publisher = {Springer US},
title = {{Chiral phonons}},
url = {http://dx.doi.org/10.1038/s41567-025-03001-9},
volume = {21},
year = {2025}
}

@article{Dornes2019,
author = {Dornes, C. and Acremann, Y. and Savoini, M. and Kubli, M. and Neugebauer, M. J. and Abreu, E. and Huber, L. and Lantz, G. and Vaz, C. A. F. and Lemke, H. and Bothschafter, E. M. and Porer, M. and Esposito, V. and Rettig, L. and Buzzi, M. and Alberca, A. and Windsor, Y. W. and Beaud, P. and Staub, U. and Zhu, Diling and Song, Sanghoon and Glownia, J. M. and Johnson, S. L.},
doi = {10.1038/s41586-018-0822-7},
issn = {14764687},
journal = {Nature},
number = {7738},
pages = {209--212},
pmid = {30602792},
publisher = {Springer US},
title = {{The ultrafast Einstein–de Haas effect}},
volume = {565},
year = {2019}
}

@article{Tauchert2022,
author = {Tauchert, S. R. and Volkov, M. and Ehberger, D. and Kazenwadel, D. and Evers, M. and Lange, H. and Donges, A. and Book, A. and Kreuzpaintner, W. and Nowak, U. and Baum, P.},
doi = {10.1038/s41586-021-04306-4},
issn = {14764687},
journal = {Nature},
number = {7895},
pages = {73--77},
pmid = {35110761},
publisher = {Springer US},
title = {{Polarized phonons carry angular momentum in ultrafast demagnetization}},
volume = {602},
year = {2022}
}

@article{Juraschek2022,
author = {Juraschek, Dominik M. and Neuman, Tom{\'{a}}{\v{s}} and Narang, Prineha},
doi = {10.1103/PhysRevResearch.4.013129},
issn = {26431564},
journal = {Phys. Rev. Res.},
number = {1},
pages = {013129},
publisher = {American Physical Society},
title = {{Giant effective magnetic fields from optically driven chiral phonons in 4f paramagnets}},
volume = {4},
year = {2022}
}

@article{Chaudhary2023,
author = {Chaudhary, Swati and Juraschek, Dominik M. and Rodriguez-Vega, Martin and Fiete, Gregory A.},
doi = {10.1103/PhysRevB.110.094401},
issn = {24699969},
journal = {Phys. Rev. B},
number = {9},
pages = {094401},
publisher = {American Physical Society},
title = {{Giant effective magnetic moments of chiral phonons from orbit-lattice coupling}},
volume = {110},
year = {2024}
}

@article{Luo2023,
author = {Luo, Jiaming and Lin, Tong and Zhang, Junjie and Chen, Xiaotong and Blackert, Elizabeth R. and Xu, Rui and Yakobson, Boris I. and Zhu, Hanyu},
doi = {10.1126/science.adi9601},
issn = {10959203},
journal = {Science},
number = {6671},
pages = {698--702},
title = {{Large effective magnetic fields from chiral phonons in rare-earth halides}},
volume = {382},
year = {2023}
}

@article{Nova2017,
arxivId = {1512.06351},
author = {Nova, T. F. and Cartella, A. and Cantaluppi, A. and F{\"{o}}rst, M. and Bossini, D. and Mikhaylovskiy, R. V. and Kimel, A. V. and Merlin, R. and Cavalleri, A.},
doi = {10.1038/nphys3925},
issn = {17452481},
journal = {Nat. Phys.},
number = {2},
pages = {132--136},
title = {{An effective magnetic field from optically driven phonons}},
volume = {13},
year = {2017}
}

@article{Baydin2022,
author = {Baydin, Andrey and Hernandez, Felix G. G. and Rodriguez-Vega, Martin and Okazaki, Anderson K. and Tay, Fuyang and Noe, G. Timothy and Katayama, Ikufumi and Takeda, Jun and Nojiri, Hiroyuki and Rappl, Paulo H. O. and Abramof, Eduardo and Fiete, Gregory A. and Kono, Junichiro},
doi = {10.1103/PhysRevLett.128.075901},
issn = {10797114},
journal = {Phys. Rev. Lett.},
number = {7},
pages = {075901},
pmid = {35244438},
publisher = {American Physical Society},
title = {{Magnetic Control of Soft Chiral Phonons in PbTe}},
url = {https://doi.org/10.1103/PhysRevLett.128.075901},
volume = {128},
year = {2022}
}

@article{Zhu2018,
author = {Zhu, Hanyu and Yi, Jun and Li, Ming Yang and Xiao, Jun and Zhang, Lifa and Yang, Chih Wen and Kaindl, Robert A. and Li, Lain Jong and Wang, Yuan and Zhang, Xiang},
doi = {10.1126/science.aar2711},
issn = {10959203},
journal = {Science},
number = {6375},
pages = {579--582},
pmid = {29420291},
title = {{Observation of chiral phonons}},
volume = {359},
year = {2018}
}

@article{Ueda2023,
author = {Ueda, Hiroki and Garc{\'{i}}a-Fern{\'{a}}ndez, Mirian and Agrestini, Stefano and Romao, Carl P. and van den Brink, Jeroen and Spaldin, Nicola A. and Zhou, Ke Jin and Staub, Urs},
doi = {10.1038/s41586-023-06016-5},
isbn = {4158602306016},
issn = {14764687},
journal = {Nature},
number = {7967},
pages = {946--950},
pmid = {37286603},
publisher = {Springer US},
title = {{Chiral phonons in quartz probed by X-rays}},
volume = {618},
year = {2023}
}

@article{Ishito2023,
author = {Ishito, Kyosuke and Mao, Huiling and Kousaka, Yusuke and Togawa, Yoshihiko and Iwasaki, Satoshi and Zhang, Tiantian and Murakami, Shuichi and Kishine, Jun-ichiro and Satoh, Takuya},
doi = {10.1038/s41567-022-01790-x},
issn = {17452481},
journal = {Nat. Phys.},
number = {1},
pages = {35--39},
publisher = {Springer US},
title = {{Truly chiral phonons in $\alpha$-HgS}},
volume = {19},
year = {2023}
}

@article{Ma2024,
author = {Ma, Bowen and Wang, Z. D. and Chen, Gang V.},
doi = {10.1103/PhysRevLett.133.246604},
issn = {10797114},
journal = {Phys. Rev. Lett.},
number = {24},
pages = {246604},
pmid = {39750327},
publisher = {American Physical Society},
title = {{Chiral Phonons Induced from Spin Dynamics via Magnetoelastic Anisotropy}},
url = {https://doi.org/10.1103/PhysRevLett.133.246604},
volume = {133},
year = {2024}
}

@article{Kahana2024,
author = {Kahana, Tom and {Bustamante Lopez}, Daniel A. and Juraschek, Dominik M.},
doi = {10.1126/sciadv.ado0722},
issn = {23752548},
journal = {Sci. Adv.},
number = {39},
pages = {eado0722},
pmid = {39321285},
title = {{Light-induced magnetization from magnonic rectification}},
volume = {10},
year = {2024}
}

@article{Minakova2025,
doi = {10.1038/s41567-026-03274-8},
year = {2026},
pages = {1100--1106},
volume = {22},
journal = {Nat. Phys.},
author = {Minakova, Olga and Paiva, Carolina and Frenzel, Maximilian and Spencer, Michael S. and Urban, Joanna M. and Ringkamp, Christoph and Wolf, Martin and Mussler, Gregor and Juraschek, Dominik M. and Maehrlein, Sebastian F.},
title = {{Observation of angular momentum transfer among crystal lattice modes}},
url = {https://www.nature.com/articles/s41567-026-03274-8},
}

@article{Runge1984,
author = {Runge, Erich and Gross, E. K. U.},
doi = {10.1103/PhysRevLett.52.997},
issn = {00319007},
journal = {Phys. Rev. Lett.},
number = {12},
pages = {997--1000},
title = {{Density-functional theory for time-dependent systems}},
volume = {52},
year = {1984}
}

@article{CastroNeto2009,
author = {{Castro Neto}, A. H. and Guinea, F. and Peres, N. M. R. and Novoselov, K. S. and Geim, A. K.},
doi = {10.1103/RevModPhys.81.109},
issn = {00346861},
journal = {Rev. Mod. Phys.},
number = {1},
pages = {109--162},
title = {{The electronic properties of graphene}},
volume = {81},
year = {2009}
}

@article{Nakada1996,
author = {Nakada, Kyoko and Fujita, Mitsutaka and Dresselhaus, Gene and Dresselhaus, Mildred S.},
doi = {10.1103/PhysRevB.54.17954},
issn = {0163-1829},
journal = {Phys. Rev. B},
number = {24},
pages = {17954--17961},
title = {{Edge state in graphene ribbons: Nanometer size effect and edge shape dependence}},
volume = {54},
year = {1996}
}

@article{Krauss2010,
author = {Krauss, Benjamin and Nemes-Incze, P{\'{e}}ter and Skakalova, Viera and Biro, L{\'{a}}szl{\'{o}} P. and von Klitzing, Klaus and Smet, Jurgen H.},
doi = {10.1021/nl102526s},
issn = {15306984},
journal = {Nano Lett.},
number = {11},
pages = {4544--4548},
pmid = {20945848},
title = {{Raman scattering at pure graphene zigzag edges}},
volume = {10},
year = {2010}
}

@article{Davies2024,
author = {Davies, C. S. and Fennema, F. G. N. and Tsukamoto, A. and Razdolski, I. and Kimel, A. V. and Kirilyuk, A.},
doi = {10.1038/s41586-024-07200-x},
issn = {14764687},
journal = {Nature},
number = {8008},
pages = {540--544},
pmid = {38600386},
publisher = {Springer US},
title = {{Phononic switching of magnetization by the ultrafast Barnett effect}},
volume = {628},
year = {2024}
}

@article{Wu2025,
author = {Wu, Fangliang and Zhou, Jing and Bao, Song and Li, Liangyue and Wen, Jinsheng and Wan, Yuan and Zhang, Qi},
doi = {10.1103/gcgl-9sbb},
issn = {10797114},
journal = {Phys. Rev. Lett.},
number = {23},
pages = {236701},
pmid = {40577747},
publisher = {American Physical Society},
title = {{Magnetic Switching of Phonon Angular Momentum in a Ferrimagnetic Insulator}},
url = {https://doi.org/10.1103/gcgl-9sbb},
volume = {134},
year = {2025}
}

@article{Ren2021,
author = {Ren, Yafei and Xiao, Cong and Saparov, Daniyar and Niu, Qian},
doi = {10.1103/PhysRevLett.127.186403},
issn = {10797114},
journal = {Phys. Rev. Lett.},
number = {18},
pages = {186403},
pmid = {34767398},
publisher = {American Physical Society},
title = {{Phonon Magnetic Moment from Electronic Topological Magnetization}},
url = {https://doi.org/10.1103/PhysRevLett.127.186403},
volume = {127},
year = {2021}
}

@article{Ohe2024,
author = {Ohe, Kazuki and Shishido, Hiroaki and Kato, Masaki and Utsumi, Shoyo and Matsuura, Hiroyasu and Togawa, Yoshihiko},
doi = {10.1103/PhysRevLett.132.056302},
issn = {10797114},
journal = {Phys. Rev. Lett.},
number = {5},
pages = {056302},
pmid = {38364155},
publisher = {American Physical Society},
title = {{Chirality-Induced Selectivity of Phonon Angular Momenta in Chiral Quartz Crystals}},
url = {https://doi.org/10.1103/PhysRevLett.132.056302},
volume = {132},
year = {2024}
}

@article{Bonini2023,
author = {Bonini, John and Ren, Shang and Vanderbilt, David and Stengel, Massimiliano and Dreyer, Cyrus E. and Coh, Sinisa},
doi = {10.1103/PhysRevLett.130.086701},
issn = {10797114},
journal = {Phys. Rev. Lett.},
number = {8},
pages = {086701},
title = {{Frequency Splitting of Chiral Phonons from Broken Time-Reversal Symmetry in CrI$_3$}},
url = {https://doi.org/10.1103/PhysRevLett.130.086701},
volume = {130},
year = {2023}
}

@article{Yang2025,
author = {Yang, R. and Zhu, Y. Y. and Steigleder, M. and Liu, Y. C. and Liu, C. C. and Qiu, X. G. and Zhang, Tiantian and Dressel, M.},
doi = {10.1103/PhysRevLett.134.196905},
issn = {10797114},
journal = {Phys. Rev. Lett.},
number = {19},
pages = {196905},
pmid = {40446270},
publisher = {American Physical Society},
title = {{Inherent Circular Dichroism of Phonons in Magnetic Weyl Semimetal Co$_3$Sn$_2$S$_2$}},
url = {https://doi.org/10.1103/PhysRevLett.134.196905},
volume = {134},
year = {2025}
}

@article{Li2020,
author = {Li, Xiaokang and Fauqu{\'{e}}, Beno{\^{i}}t and Zhu, Zengwei and Behnia, Kamran},
doi = {10.1103/PhysRevLett.124.105901},
issn = {10797114},
journal = {Phys. Rev. Lett.},
number = {10},
pages = {105901},
pmid = {32216396},
title = {{Phonon Thermal Hall Effect in Strontium Titanate}},
volume = {124},
year = {2020}
}

@article{Grissonnanche2019,
author = {Grissonnanche, G. and Legros, A. and Badoux, S. and Lefran{\c{c}}ois, E. and Zatko, V. and Lizaire, M. and Lalibert{\'{e}}, F. and Gourgout, A. and Zhou, J. S. and Pyon, S. and Takayama, T. and Takagi, H. and Ono, S. and Doiron-Leyraud, N. and Taillefer, L.},
doi = {10.1038/s41586-019-1375-0},
issn = {14764687},
journal = {Nature},
number = {7765},
pages = {376--380},
pmid = {31316196},
publisher = {Springer US},
title = {{Giant thermal Hall conductivity in the pseudogap phase of cuprate superconductors}},
url = {http://dx.doi.org/10.1038/s41586-019-1375-0},
volume = {571},
year = {2019}
}

@article{Choi2024,
author = {Choi, In Hyeok and Jeong, Seung Gyo and Song, Sehwan and Park, Sungkyun and Shin, Dong Bin and Choi, Woo Seok and Lee, Jong Seok},
doi = {10.1038/s41565-024-01719-w},
issn = {17483395},
journal = {Nat. Nanotechnol.},
number = {9},
pages = {1277--1282},
pmid = {38997512},
publisher = {Springer US},
title = {{Real-time dynamics of angular momentum transfer from spin to acoustic chiral phonon in oxide heterostructures}},
url = {http://dx.doi.org/10.1038/s41565-024-01719-w},
volume = {19},
year = {2024}
}

@article{Meng2008,
author = {Meng, Sheng and Kaxiras, Efthimios},
doi = {10.1063/1.2960628},
issn = {00219606},
journal = {J. Chem. Phys.},
number = {5},
pages = {054110},
title = {{Real-time, local basis-set implementation of time-dependent density functional theory for excited state dynamics simulations}},
volume = {129},
year = {2008}
}

@article{Lian2018,
author = {Lian, Chao and Guan, Mengxue and Hu, Shiqi and Zhang, Jin and Meng, Sheng},
doi = {10.1002/adts.201800055},
issn = {25130390},
journal = {Adv. Theory Simul.},
number = {8},
pages = {1800055},
title = {{Photoexcitation in Solids: First-Principles Quantum Simulations by Real-Time TDDFT}},
volume = {1},
year = {2018}
}

@article{Zhang2024,
author = {Zhang, Shuai and Luo, Kaifa and Zhang, Tiantian},
doi = {10.1038/s41524-024-01440-1},
issn = {20573960},
journal = {npj Comput. Mater.},
number = {1},
pages = {264},
publisher = {Springer US},
title = {{Understanding chiral charge-density wave by frozen chiral phonon}},
url = {http://dx.doi.org/10.1038/s41524-024-01440-1},
volume = {10},
year = {2024}
}

@article{Juraschek2019,
author = {Juraschek, Dominik M. and Spaldin, Nicola A.},
doi = {10.1103/PhysRevMaterials.3.064405},
issn = {24759953},
journal = {Phys. Rev. Mater.},
number = {6},
pages = {064405},
publisher = {American Physical Society},
title = {{Orbital magnetic moments of phonons}},
volume = {3},
year = {2019}
}

@article{Juraschek2017,

author = {Juraschek, Dominik M. and Fechner, Michael and Balatsky, Alexander V. and Spaldin, Nicola A.},
doi = {10.1103/PhysRevMaterials.1.014401},
issn = {24759953},
journal = {Phys. Rev. Mater.},
number = {1},
pages = {014401},
title = {{Dynamical multiferroicity}},
volume = {1},
year = {2017}
}

@article{Tully1990,
author = {Tully, John C.},
doi = {10.1063/1.459170},
issn = {00219606},
journal = {J. Chem. Phys.},
number = {2},
pages = {1061--1071},
title = {{Molecular dynamics with electronic transitions}},
volume = {93},
year = {1990}
}

@misc{Zhang2026,
  author       = {Zhang, Shengjie and Hu, Shiqi and Feng, Xianghe
                  and Yang, Qing and Chen, Daqiang and Meng, Sheng},
  howpublished = {Supplemental Material},
  year         = {2026},
  note         = {Available alongside the online version of this article}
}

@ARTICLE{6312298,
  author={K{\aa}sa, I.},
  journal={IEEE Trans. Instrum. Meas.}, 
  title={A circle fitting procedure and its error analysis}, 
  year={1976},
  volume={25},
  number={1},
pages = {8--14},
  doi={10.1109/TIM.1976.6312298}}

@article{Ferrari2013,

author = {Ferrari, Andrea C. and Basko, Denis M.},
doi = {10.1038/nnano.2013.46},
issn = {17483395},
journal = {Nat. Nanotechnol.},
number = {4},
pages = {235--246},
pmid = {23552117},
publisher = {Nature Publishing Group},
title = {{Raman spectroscopy as a versatile tool for studying the properties of graphene}},
volume = {8},
year = {2013}
}

@article{Hubener2018,
author = {H{\"{u}}bener, Hannes and {De Giovannini}, Umberto and Rubio, Angel},
doi = {10.1021/acs.nanolett.7b05391},
issn = {15306992},
journal = {Nano Lett.},
number = {2},
pages = {1535--1542},
pmid = {29361223},
title = {{Phonon Driven Floquet Matter}},
volume = {18},
year = {2018}
}

@article{Nabei2026,
author = {Nabei, Yoji and Yang, Cong and Sun, Hong and Jones, Hana and Mai, Thuc and Wang, Tian and Bodin, Rikard and Pandey, Binod and Wang, Ziqi and Xiong, Yuzan and Comstock, Andrew H. and Ewing, Benjamin and Bingen, John and Sun, Rui and Smirnov, Dmitry and Zhang, Wei and Hoffmann, Axel and Rao, Rahul and Hu, Ming and Vardeny, Z. Valy and Yan, Binghai and Li, Xiaosong and Zhou, Jun and Liu, Jun and Sun, Dali},
doi = {10.1038/s41567-025-03134-x},
issn = {1745-2473},
journal = {Nat. Phys.},
pages = {245--252},
publisher = {Springer US},
title = {{Orbital Seebeck effect induced by chiral phonons}},
url = {https://www.nature.com/articles/s41567-025-03134-x},
volume = {22},
year = {2026}
}

@article{Wang2026,
doi = {10.1038/s41563-026-02549-y},
pages = {1140--1145},
author = {Wang, Fei and Cai, Xuanxi and Tang, Xiao and Lu, Jinxi and Chen, Wanying and Sheng, Tianshuang and Feng, Runfa and Zhong, Haoyuan and Zhang, Hongyun and Yu, Pu and Zhou, Shuyun},
issn = {1476-1122},
journal = {Nat. Mater.},
publisher = {Springer US},
title = {{Observation of Floquet-induced gap in graphene}},
url = {https://www.nature.com/articles/s41563-026-02549-y},
volume = {25},
year = {2026}
}

@article{Budde2016,
  author  = {Budde, Harald and Coca-L{\'o}pez, Nicol{\'a}s and Shi, Xian
             and Ciesielski, Richard and Lombardo, Antonio and Yoon, Duhee
             and Ferrari, Andrea C. and Hartschuh, Achim},
  title   = {Raman Radiation Patterns of Graphene},
  journal = {ACS Nano},
  volume  = {10},
  number  = {2},
  pages   = {1756--1763},
  year    = {2016},
  doi     = {10.1021/acsnano.5b06631}
}

@article{Shinohara2010,
  title = {Coherent phonon generation in time-dependent density functional theory},
  author = {Shinohara, Y. and Yabana, K. and Kawashita, Y. and Iwata, J.-I. and Otobe, T. and Bertsch, G. F.},
  journal = {Phys. Rev. B},
  volume = {82},
  pages = {155110},
  year = {2010},
  doi = {10.1103/PhysRevB.82.155110}
}

\end{document}